\documentclass[journal]{IEEEtran}

\usepackage[OT1]{fontenc}
\usepackage{amsmath,amssymb,amsfonts}
\usepackage{bm}
\newcommand{\IRindicator}{\mathord{\includegraphics[width=6.02777pt,height=6.44444pt]{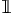}}}
\usepackage{algorithm}
\usepackage{algorithmic}
\usepackage{array}
\usepackage{booktabs}
\usepackage{graphicx}
\usepackage{subcaption}
\usepackage{stfloats}
\usepackage{cite}
\usepackage{url}
\usepackage{textcomp}
\usepackage{xcolor}

\graphicspath{{./}}

\begin{document}

\title{Environment-Aware Deployment of Interference-Reduction RISs for Indoor Dense Networks}

\author{Wenji Xi, Haonan Hu, Yu Zheng, Zhicheng Du, Gang Yu, Jiliang Zhang, and Jie Zhang
\thanks{Corresponding author: Haonan Hu.}
\thanks{Wenji Xi and Yu Zheng are with the School of Electrical and Electronic Engineering, University of Sheffield, Sheffield, U.K. Haonan Hu is with the School of Communication and Information Engineering, Chongqing University of Posts and Telecommunications, Chongqing 400065, China. Zhicheng Du is with Tsinghua Shenzhen International Graduate School, Shenzhen, China. Gang Yu is with the 6G Innovation Centre, Institute for Communication Systems, University of Surrey, Guildford, U.K. Jiliang Zhang is with the College of Information Science and Engineering, Northeastern University, Shenyang, China. Jie Zhang is with Ranplan Wireless Network Design Ltd., Cambridge, U.K.}}

\let\IEEEsubmissionHuge\Huge
\renewcommand{\Huge}{\fontsize{22}{26}\selectfont}
\maketitle
\let\Huge\IEEEsubmissionHuge

\begin{abstract}
Indoor dense wireless networks are increasingly constrained by co-channel interference, and area-based interference-reduction reconfigurable intelligent surfaces (IR-RISs) offer a passive approach to interference mitigation by reshaping the propagation environment. However, existing area-based IR-RIS studies typically consider entire-wall or predetermined-region deployments, without systematically accounting for the spatially non-uniform interference distributions imposed by indoor geometry. This paper proposes an environment-aware IR-RIS deployment framework that optimizes the allocation of limited IR-RIS resources in realistic indoor layouts. Deterministic ray tracing is first employed to characterize the received signal strength and phase of individual interference paths, together with their interactions with wall regions. The resulting propagation-path records enable repeated evaluation of candidate deployments without rerunning ray tracing and are used to construct an environment-specific interference distribution (ID) that identifies interference-critical wall regions. A practical deployment cost model is also developed to account for both the total deployed RIS length and the fixed control-unit costs associated with spatially separated IR-RIS panels. Building on these components, ID-guided genetic algorithm (GA) and simulated annealing (SA) methods prioritize interference-critical regions and generate budget-feasible initial deployments, thereby improving search efficiency. Numerical evaluations across four indoor layouts demonstrate that the proposed ID-guided methods outperform their full-bin counterparts in average spectral efficiency under most tested budgets, achieving gains of up to 5.84 bps/Hz while converging faster. Furthermore, the proposed framework achieves a measured runtime speedup of up to $124.3\times$ compared with optimization that directly invokes ray tracing for each fitness evaluation.
\end{abstract}

\section{Introduction}
\IEEEPARstart{I}{t} is estimated that approximately 80--96\% of mobile data traffic will be generated indoors \cite{jzhang22}, driven by high-bandwidth services such as cloud computing, augmented reality, and ultra-high-definition video streaming. Meeting this demand has encouraged the deployment of ultra-dense networks (UDNs). However, densification also intensifies co-channel interference, which can substantially degrade network performance and the quality of service experienced by user equipment (UE) \cite{yatong20}.

In indoor environments, room geometry and material properties determine how interfering signals propagate through transmission, reflection, and blockage, resulting in a site-specific interference distribution \cite{zhengqing15}. This dependence creates an opportunity to suppress interference by controlling its propagation. Reconfigurable intelligent surfaces (RISs) enable such control by adjusting the amplitude and phase of incident waves. Specifically, RISs configured for interference reduction, referred to as interference-reduction RISs (IR-RISs), can attenuate or redirect interfering signals to reduce the interference received by UEs.

IR-RISs can be broadly divided into location-based and area-based designs \cite{Hu2026Deploying}. Location-based IR-RISs normally operate in reflection or transmission mode and suppress interference at a finite set of UE positions by optimising element-wise phase and amplitude. For example, \cite{Jianpeng23} used deep reinforcement learning to control RIS phase shifts for co-channel interference suppression in high-speed railway networks, while \cite{linsong24} designed discrete reflection coefficients for over-the-air interference suppression under practical hardware constraints. These designs can provide substantial gains, but they depend on sufficiently accurate channel state information and must be reconfigured as UE locations or channels change.

Area-based IR-RISs instead suppress interference over a target region and can operate in absorption mode without UE-specific phase control. This region-oriented operation avoids the repeated channel estimation and re-optimisation required by location-based designs, thereby reducing control and optimisation overhead \cite{Hu2026Deploying}. Near-perfect absorption has been demonstrated through controllable impedance matching \cite{Sasmita22} and metamaterial absorbers \cite{watt12}. Related indoor studies used a periodic comb frequency-selective surface to reduce interference between Wi-Fi access points \cite{Davenport13}, deployed IR-RISs over entire walls to block penetration interference \cite{Rubab22}, and employed frequency-selective wallpaper for approximately 20~dB attenuation at 5~GHz \cite{Rodriguez20}. Frequency-selective interference suppression was also demonstrated using a filtering RIS in a smart-office environment, with approximately 20~dB out-of-band suppression while preserving in-band transmission \cite{Liang2024}.

Existing area-based IR-RIS studies generally consider deployment over entire walls \cite{Rubab22} or predetermined corridor or wall regions \cite{Davenport13}. Although these studies demonstrate the potential for interference suppression, they provide limited guidance on allocating finite IR-RIS resources in a given indoor environment. Our prior study \cite{Hu2026Deploying} took an initial step by using interference-path modelling to guide IR-RIS placement. However, its case study was limited to penetration interference and accounted for deployment cost solely through RIS length. In indoor environments, reflected paths can also contribute substantial interference and may become dominant under certain geometries \cite{Xi2026IRRIS}, changing which wall regions should be prioritised. It is therefore important to characterise the interference distribution of each environment before selecting deployment locations. Furthermore, each separate IR-RIS requires a control unit, so deployments with the same total RIS length can incur different costs. Cost-effective IR-RIS placement therefore requires considering both the interference distribution and the costs associated with RIS length and separate control units.

To address this deployment problem, we develop an environment-aware framework for area-based IR-RISs that links site-specific interference propagation to spatial deployment decisions. The framework characterises transmitted and reflected interference paths to evaluate how selected wall regions affect the spatially averaged spectral efficiency (SE). A practical deployment cost model is introduced to account for both RIS length and the control unit required by each separate IR-RIS. Based on this framework, an interference-distribution-based (ID-based) optimisation method guides a genetic algorithm (GA) and simulated annealing (SA) to identify cost-effective deployments under a finite budget.

The main contributions of this paper are summarised as follows:
\begin{itemize}
	\item We establish an environment-aware deployment model for area-based IR-RISs that relates the coverage of wall regions to spatially averaged SE through site-specific transmitted and reflected interference paths. The model supports the joint selection of deployment locations and coverage lengths across multiple candidate walls.
	\item We formulate a budget-constrained deployment problem that jointly accounts for RIS length and the control-unit cost of each separate IR-RIS.
	\item We develop an ID-guided optimisation method that focuses the search on interference-relevant wall regions and provides budget-feasible initial solutions for GA and SA. Together with score-guided repair and reusable path-based SE evaluation, it improves search efficiency without rerunning ray tracing for each candidate deployment.
	\item We evaluate the proposed framework across four indoor layouts, demonstrating average SE gains of up to 5.84 bps/Hz over the corresponding full-bin methods. In a representative runtime comparison, the combined path-record and ID-guided framework achieves a speedup of up to $124.3\times$ over direct ray-tracing-coupled optimisation.
\end{itemize}

The remainder of this paper is organised as follows. Section~\ref{sec:system_model} presents the ray-tracing-based system model. Section~\ref{sec:problem_method} formulates the cost-aware deployment problem and develops the proposed environment-aware optimisation framework. Section~\ref{sec:numerical_results} presents the numerical results. Section~\ref{sec:conclusion} concludes the paper.

\section{System Model}\label{sec:system_model}

\begin{figure}[!t]
	\centering
	\includegraphics[width=0.48\textwidth]{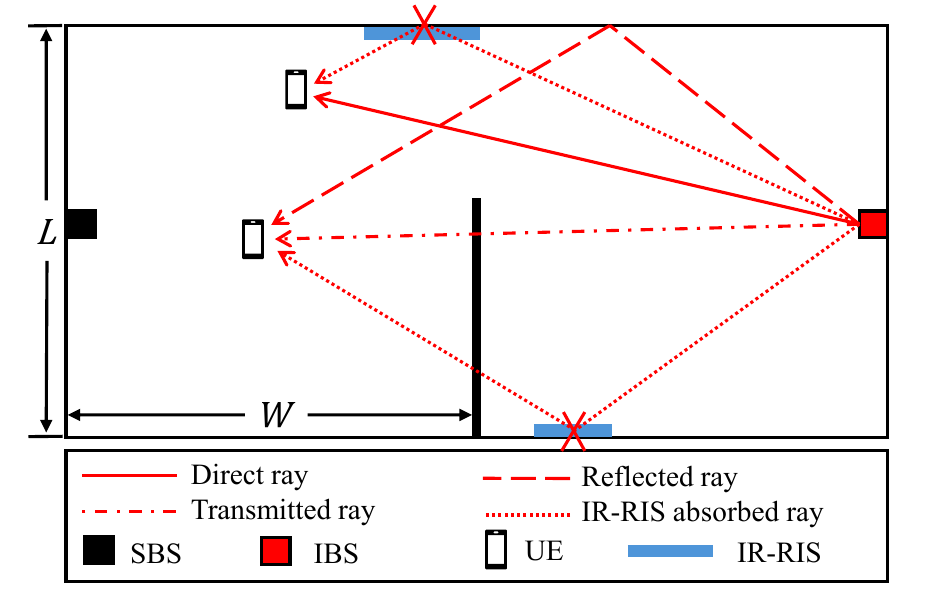}
	\caption{Considered indoor dense network with wall-mounted area-based IR-RIS deployment.}
	\label{fig:system_model}
\end{figure}

As shown in Fig.~\ref{fig:system_model}, we consider a typical indoor dense network scenario composed of two adjacent rooms, each with dimensions $L\times W$. Each room contains one base station (BS), and each UE is associated with the BS in the same room \cite{lin2024evaluation}. We focus on UEs in the left room. The BS in the left room is the serving BS (SBS), located at the centre of the left wall, and the BS in the right room is the interfering BS (IBS), located at the centre of the right wall. The UEs are uniformly distributed within the left room.

Propagation between the BSs and UEs is characterised using deterministic ray tracing \cite{zhengqing15}. We consider direct, transmitted, and reflected paths, while omitting diffraction and scattering. Before IR-RIS deployment, the interference field at UE position $\mathbf{x}$ is obtained by coherently summing the complex electric-field contributions of the $M$ propagation paths from the IBS:
\begin{equation}
	\mathbf{E}(\mathbf{x}) =
	\sum_{i=1}^{M} \mathbf{e}_{i}(\mathbf{x}) e^{-jkd_i(\mathbf{x})},
\end{equation}
where $\mathbf{e}_{i}(\mathbf{x})$ is the electric-field amplitude accounting for propagation, reflection, and transmission losses along the $i$-th path, $k=2\pi/\lambda$ is the free-space wave number, and $d_i(\mathbf{x})$ is the total geometric length of that path. We denote the complete complex contribution of this path by $\mathbf{a}_i(\mathbf{x})=\mathbf{e}_{i}(\mathbf{x})e^{-jkd_i(\mathbf{x})}$.

To model IR-RIS deployment, the available wall boundary is discretised into $K$ contiguous bins with uniform length $L_u$. Let $\mathbf{z}=[z_1,\ldots,z_K]^{\mathsf T}\in\{0,1\}^{K}$ denote the deployment vector, where $z_k=1$ indicates that the $k$-th wall bin is covered by IR-RIS and $z_k=0$ otherwise. For each interference path $i$, ray tracing records $\mathbf{a}_i(\mathbf{x})$ and the set of wall bins intersected by that path, denoted by $\mathcal{P}_i(\mathbf{x})$. We adopt a full-absorption model for IR-RISs, motivated by studies on perfect or near-perfect absorption \cite{Sasmita22,watt12,Landy2008}. Under this model, an interference path is fully absorbed when it intersects a bin covered by IR-RIS. Its contribution is excluded from the received interference field. The corresponding path-survival indicator is therefore
\begin{equation}
	\IRindicator{}_{\mathrm{IR}}^{(i)}(\mathbf{x},\mathbf{z})
	=
	\prod_{k\in \mathcal{P}_i(\mathbf{x})}(1-z_k),
\end{equation}
which equals zero if the path intersects any covered bin and one otherwise. With IR-RIS deployment, the interference field becomes
\begin{equation}
	\mathbf{E}'(\mathbf{x},\mathbf{z}) =
	\sum_{i=1}^{M}
	\IRindicator{}_{\mathrm{IR}}^{(i)}(\mathbf{x},\mathbf{z})
	\mathbf{a}_{i}(\mathbf{x}).
\end{equation}

The corresponding received interference power is
\begin{equation}
	P_{\mathrm{I}}(\mathbf{x},\mathbf{z}) =
	\frac{\left|\mathbf{E}'(\mathbf{x},\mathbf{z})\right|^2}{2\eta} A_{\mathrm{e}},
\end{equation}
where $\eta$ is the free-space impedance and $A_{\mathrm{e}}=\lambda^2G_{\mathrm{r}}/(4\pi)$ is the receive antenna effective aperture with gain $G_{\mathrm{r}}$. The desired SBS--UE signal power, denoted by $P_{\mathrm{S}}(\mathbf{x})$, is obtained using ray tracing and assumed to remain unchanged by IR-RIS deployment. The resulting signal-to-interference-plus-noise ratio (SINR) is
\begin{equation}
	\label{eq:SINR}
	\Gamma(\mathbf{x},\mathbf{z}) =
	\frac{P_{\mathrm{S}}(\mathbf{x})}
	{P_{\mathrm{I}}(\mathbf{x},\mathbf{z})+\sigma^2},
\end{equation}
where $\sigma^2$ is the thermal noise power.

\section{Problem Formulation and Environment-Aware Deployment Framework}
\label{sec:problem_method}

This section presents the deployment cost model, formulates the budget-constrained SE maximisation problem, and develops the ID-guided optimisation framework.

\subsection{Practical Deployment Cost Model}
\label{subsec:cost_model}

The deployment cost consists of RIS material and control hardware costs. The material cost scales with the deployed length, represented by the number of active bins in the discretised wall model. Each separate IR-RIS panel also requires a control unit, so its deployment incurs a fixed hardware cost in addition to the material cost.

These two cost components can have different orders of magnitude. The cost information collected for this study indicates that PCB-level RIS unit-cell fabrication can vary from about \$0.22 per unit cell for small production volume to about \$0.09 per unit cell at larger volume, while typical control platforms range from low-cost MCUs at about \$5--\$30 to SBC- or FPGA-based controllers at about \$100--\$500 \cite{ETSI_RIS004}. Therefore, a deployment model that only counts total RIS length cannot fully represent the cost difference between one continuous panel and several separated panels with the same total length.

In this paper, adjacent active bins on the same wall are treated as one physical IR-RIS panel. Let $N_{\mathrm{panel}}(\mathbf{z})$ denote the number of IR-RIS panels, let $C_{\mathrm{unit}}$ be the unit-length RIS material cost, and let $C_{\mathrm{control}}$ be the control-unit cost of one independent IR-RIS panel. Before normalisation, the total deployment cost is expressed as
\begin{equation}
	\label{eq:total_cost}
	C_{\mathrm{all}}(\mathbf{z})
	=
	N_{\mathrm{panel}}(\mathbf{z})C_{\mathrm{control}}
	+
	C_{\mathrm{unit}}L_u\sum_{k=1}^{K}z_k .
\end{equation}
The two terms in \eqref{eq:total_cost} distinguish the fixed cost per panel from the material cost associated with its length. To express the deployment budget relative to the cost of one control unit, we normalise \eqref{eq:total_cost} by $C_{\mathrm{control}}$ and define
\begin{equation}
	C_{\mathrm{ratio}} \triangleq \frac{C_{\mathrm{unit}}}{C_{\mathrm{control}}},
\end{equation}
which gives the normalised deployment cost
\begin{equation}
	\label{eq:group_aware_cost}
	C_{\mathrm{norm}}(\mathbf{z})
	=
	N_{\mathrm{panel}}(\mathbf{z})+
	C_{\mathrm{ratio}}L_u\sum_{k=1}^{K}z_k .
\end{equation}
In this form, each RIS panel contributes one normalised control-unit cost, and each active bin contributes a material cost of $C_{\mathrm{ratio}}L_u$. The budget can therefore be allocated to additional panels or to extending existing ones.

\subsection{Problem Formulation}

With the deployment cost defined, we seek to allocate the available IR-RIS resources to maximise the average SE of UEs in the left room under a given deployment budget. Using \eqref{eq:SINR}, the average SE is expressed as
\begin{equation}
	\mathrm{SE}_{\mathrm{avg}}(\mathbf{z})
	=
	\mathbb{E}_{\mathbf{x}}
	\left[
	\log_{2}\left(1+\Gamma(\mathbf{x},\mathbf{z})\right)
	\right].
\end{equation}
The expectation is taken over UE positions uniformly distributed in the left room. We select the wall bins to maximise this spatial average subject to the deployment budget, giving
\begin{equation}
	\begin{aligned}
		\label{eq:opti}
		\max_{\mathbf{z}} \quad &
		\mathrm{SE}_{\mathrm{avg}}(\mathbf{z}) \\
		\textrm{s.t.} \quad &
		C_{\mathrm{norm}}(\mathbf{z})\leq C_{\mathrm{norm}}^{\max},\\
		&
		z_k\in\{0,1\},\quad k=1,\ldots,K,
	\end{aligned}
\end{equation}
where $C_{\mathrm{norm}}(\mathbf{z})$ is given by \eqref{eq:group_aware_cost} and $C_{\mathrm{norm}}^{\max}$ is the available normalised deployment budget. The deployment variables are restricted to the available wall bins, with spatial resolution $L_u$. This representation allows deployment locations and coverage lengths to be selected jointly across the candidate walls, with the resulting panel arrangement accounted for in the cost constraint.

Problem \eqref{eq:opti} is a combinatorial non-convex optimisation problem with binary deployment variables. The effect of activating a bin on SE depends on which interference paths survive under the other selected bins. Its cost also depends on the surrounding active bins. Adding a bin incurs a material cost of $C_{\mathrm{ratio}}L_u$, but may also create a new panel with an additional control-unit cost or join two panels and save one control unit. These characteristics prevent direct application of standard convex optimisation methods, while exhaustive search becomes impractical as the number of wall bins increases.

\subsection{Proposed Environment-Aware Optimisation Framework}

To address these difficulties, we propose an environment-aware optimisation framework that uses the ID to guide the deployment search.

Ray tracing is first used to construct an ID over the wall bins for the given indoor layout. The ID then guides the selection of promising candidate bins and the construction of a budget-feasible initial deployment. GA or SA refines the deployment within the reduced candidate set. Algorithm~\ref{alg:id_deployment} summarises this offline planning procedure, which is explained in the following three stages.

\begin{algorithm}[!t]
	\caption{Environment-Aware IR-RIS Deployment Under the Practical Cost Model}
	\label{alg:id_deployment}
	\footnotesize
	\textbf{Input:} probe UEs, wall bins, budget $C_{\mathrm{norm}}^{\max}$, cost ratio $C_{\mathrm{ratio}}$\\
	\textbf{Output:} deployment vector $\mathbf{z}^{\star}$
	\begin{algorithmic}[1]
		\STATE Place probe UEs uniformly in the target room.\label{algstep:path_start}
		\FOR{each probe UE}
			\STATE Perform deterministic ray tracing from the IBS.
			\STATE Record the complex received contribution and wall-bin intersections of each interference path.
		\ENDFOR\label{algstep:path_end}
		\STATE Aggregate recorded path powers on wall bins to obtain $P_{\mathrm{int}}(k)$.\label{algstep:id_score}
		\STATE Rank all wall bins according to $P_{\mathrm{int}}(k)$.\label{algstep:rank_bins}
		\STATE Construct a budget-feasible ID-greedy deployment $\mathbf{z}^{\mathrm{ID}}$.\label{algstep:initial_deployment}
		\STATE Build a reduced candidate set $\Omega^{\mathrm{ID}}$ from top-ranked bins and neighbouring bins.\label{algstep:candidate_set}
		\STATE Use $\mathbf{z}^{\mathrm{ID}}$ as a warm-start solution for GA or SA.\label{algstep:warm_start}
		\STATE Optimise the average SE using ID-guided GA or SA with feasibility repair under the practical cost model.\label{algstep:optimise}
		\STATE \textbf{return} the best feasible deployment $\mathbf{z}^{\star}$.\label{algstep:return}
	\end{algorithmic}
\end{algorithm}

\subsubsection{Reusable Path Records and ID Construction (Steps~\ref{algstep:path_start}--\ref{algstep:id_score})}
In Steps~\ref{algstep:path_start}--\ref{algstep:path_end}, ray tracing is performed once for each uniformly placed probe UE to build the path records. For UE $u$, let $\mathcal{M}_u$ denote the set of interference paths from the IBS. Each path $i\in\mathcal{M}_u$ is stored as its complex received contribution $\mathbf{a}_{u,i}$ and intersected wall-bin set $\mathcal{P}_{u,i}$.

Step~\ref{algstep:id_score} uses the same records to construct the ID. The individual path power $p_{u,i}$ is obtained from the squared magnitude of $\mathbf{a}_{u,i}$ using the received-power normalisation in the system model. These powers are aggregated over the probe UEs and paths intersecting each wall bin, giving the ID score of bin $k$ as
\begin{equation}
	\label{eq:id_score}
	P_{\mathrm{int}}(k)
	=
	\sum_{u}
	\sum_{i\in\mathcal{M}_u}
	p_{u,i}\IRindicator{}\!\left(k\in\mathcal{P}_{u,i}\right).
\end{equation}
Here, $\IRindicator{}(\cdot)$ equals one when the condition is true and zero otherwise. Bins intersected by interference paths with larger aggregate power receive higher scores.

\subsubsection{ID-Guided Initial Deployment and Candidate Selection (Steps~\ref{algstep:rank_bins}--\ref{algstep:candidate_set})}
Step~\ref{algstep:rank_bins} ranks all wall bins in descending order of $P_{\mathrm{int}}(k)$. Using this ranking, Step~\ref{algstep:initial_deployment} builds a budget-feasible initial deployment $\mathbf{z}^{\mathrm{ID}}$. Starting from an empty deployment, bins are considered in this order and activated only if the resulting cost satisfies the budget in \eqref{eq:opti}. The cost is recomputed after each tentative activation to account for both the added length and any change in the number of panels.

Step~\ref{algstep:candidate_set} then constructs a reduced candidate set $\Omega^{\mathrm{ID}}\subseteq\{1,\ldots,K\}$ from top-ranked bins and their neighbours. Neighbouring bins are included because they are more likely to extend an existing IR-RIS panel, incurring only material cost without requiring an additional control unit. Let $K_{\mathrm{ID}}=|\Omega^{\mathrm{ID}}|$ denote the candidate-set size for the corresponding optimiser.

\subsubsection{Metaheuristic Optimisation Under the Practical Cost Model (Steps~\ref{algstep:warm_start}--\ref{algstep:return})}
Step~\ref{algstep:warm_start} initialises GA or SA with $\mathbf{z}^{\mathrm{ID}}$. The optimiser then searches within $\Omega^{\mathrm{ID}}$ in Step~\ref{algstep:optimise}, adjusting the lengths and arrangement of the IR-RIS panels to improve the average SE.

Since crossover, mutation, and neighbourhood perturbation may violate the budget, each generated deployment is repaired before fitness evaluation. The repair removes active bins in ascending ID-score order until the budget is satisfied, then adds inactive bins in descending ID-score order whenever the budget allows.

For each repaired candidate deployment, contributions from paths intersecting IR-RIS-covered bins are excluded from the received interference field, as specified in Section~\ref{sec:system_model}. The remaining complex contributions are coherently summed to evaluate the interference power and average SE. The resulting fitness is
\begin{equation}
	\label{eq:fitness}
	F(\mathbf{z})
	=
	\mathrm{SE}_{\mathrm{avg}}(\mathbf{z})
	-
	\beta
	\left[
	C_{\mathrm{norm}}(\mathbf{z})-C_{\mathrm{norm}}^{\max}
	\right]_{+}^{2},
\end{equation}
where $[a]_+=\max(a,0)$ and $\beta>0$ is the penalty coefficient. The penalty term vanishes for feasible deployments after repair. GA or SA repeats candidate generation, repair, and fitness evaluation until its prescribed iteration limit is reached. Step~\ref{algstep:return} then returns the best feasible deployment found during the search. The optimiser settings are given in Table~\ref{tab:optimizer_parameters}.

\subsection{Computational Complexity Analysis}

We compare three implementations of the deployment optimisation: direct GA/SA, full-bin GA/SA using path records, and ID-guided GA/SA. They differ in whether ray tracing is repeated for each candidate and whether the search covers all wall bins. Table~\ref{tab:complexity_summary} summarises these differences.

\subsubsection{Direct GA/SA}
The direct implementation searches all $K$ wall bins and reruns ray tracing for each candidate deployment before evaluating its SE. Let $C_{\mathrm{RT}}$ denote the cost of one ray-tracing pass over the probe UEs, including calculation and storage of the path information. Let $C_{\mathrm{eval}}(d)$ denote an upper bound on the cost of generating and repairing a candidate with $d$ binary variables and evaluating its SE from the resulting path information. This term includes the deployment-cost calculations required during repair.

With $P_{\mathrm{GA}}$ candidates per generation and $G_{\mathrm{GA}}$ generations, the direct GA complexity scales as
\begin{equation}
	\mathcal{O}_{\mathrm{GA,direct}}
	=
	\mathcal{O}\!\left(G_{\mathrm{GA}}P_{\mathrm{GA}}
	\left(C_{\mathrm{RT}}+C_{\mathrm{eval}}(K)\right)\right).
\end{equation}
For SA, $Q_{\mathrm{SA}}$ candidate trials at each of $T_{\mathrm{SA}}$ temperature levels give
\begin{equation}
	\mathcal{O}_{\mathrm{SA,direct}}
	=
	\mathcal{O}\!\left(T_{\mathrm{SA}}Q_{\mathrm{SA}}
	\left(C_{\mathrm{RT}}+C_{\mathrm{eval}}(K)\right)\right).
\end{equation}
In both cases, the ray-tracing cost is repeated throughout the search.

\subsubsection{Full-Bin Optimisation Using Path Records}
For a fixed indoor layout and BS locations, this implementation performs ray tracing once and stores the complex path contributions and wall-bin intersections. Each candidate deployment is then evaluated by updating which recorded paths survive and summing their contributions. The search still covers all $K$ bins.

The one-time tracing cost is therefore separated from the repeated candidate processing. The full-bin GA and SA complexities become
\begin{equation}
	\mathcal{O}_{\mathrm{GA,full}}
	=
	C_{\mathrm{RT}}
	+
	\mathcal{O}\!\left(G_{\mathrm{GA}}P_{\mathrm{GA}}
	C_{\mathrm{eval}}(K)\right),
\end{equation}
and
\begin{equation}
	\mathcal{O}_{\mathrm{SA,full}}
	=
	C_{\mathrm{RT}}
	+
	\mathcal{O}\!\left(T_{\mathrm{SA}}Q_{\mathrm{SA}}
	C_{\mathrm{eval}}(K)\right).
\end{equation}
Path-record reuse thus avoids repeated propagation analysis while retaining the full deployment search space.

\subsubsection{ID-Guided Optimisation}
Using the path records, the ID-guided implementation first constructs the ID and ranks the wall bins by their scores. The ranking guides construction of a budget-feasible initial deployment and a reduced candidate set $\Omega^{\mathrm{ID}}$ of $K_{\mathrm{ID}}$ bins. GA or SA then refines the deployment within this set, using ID scores to guide bin removal and addition during budget repair. The recorded path contributions are reused to evaluate each candidate's SE without repeating ray tracing.

Let $C_{\mathrm{ID}}$ denote the total preprocessing cost for one optimisation run. It includes ray tracing and path-record construction, ID accumulation and ranking, and construction of the feasible initial deployment and reduced candidate set. The ID-guided GA and SA complexities are
\begin{equation}
	\mathcal{O}_{\mathrm{GA+ID}}
	=
	C_{\mathrm{ID}}
	+
	\mathcal{O}\!\left(G_{\mathrm{GA}}P_{\mathrm{GA}}
	C_{\mathrm{eval}}(K_{\mathrm{ID}})\right),
\end{equation}
and
\begin{equation}
	\mathcal{O}_{\mathrm{SA+ID}}
	=
	C_{\mathrm{ID}}
	+
	\mathcal{O}\!\left(T_{\mathrm{SA}}Q_{\mathrm{SA}}
	C_{\mathrm{eval}}(K_{\mathrm{ID}})\right).
\end{equation}
Compared with full-bin path-record search, ID guidance reduces the number of binary variables handled during candidate generation and repair from $K$ to $K_{\mathrm{ID}}$. The recorded paths are still used to evaluate the SE of each candidate. The measured runtime comparison in Section~\ref{subsec:runtime_comparison} evaluates the computational savings from path-record reuse and ID guidance.

\begin{table*}[!t]
	\centering
	\caption{Comparison of ray-tracing use and search variables in the three optimisation implementations.}
	\label{tab:complexity_summary}
	\begin{tabular}{llll}
		\toprule
		Implementation & Ray tracing & Search variables & ID guidance \\
		\midrule
		Direct GA/SA & At each fitness evaluation & $K$ & No \\
		Full-bin GA/SA with path records & Once before the search & $K$ & No \\
		ID-guided GA/SA & Once before the search & $K_{\mathrm{ID}}$ & Yes \\
		\bottomrule
	\end{tabular}
\end{table*}

\section{Numerical Results}
\label{sec:numerical_results}

\subsection{Simulation Setup}

\begin{figure*}[!t]
	\centering
	\begin{subfigure}[t]{0.24\textwidth}
		\centering
		\includegraphics[width=\textwidth]{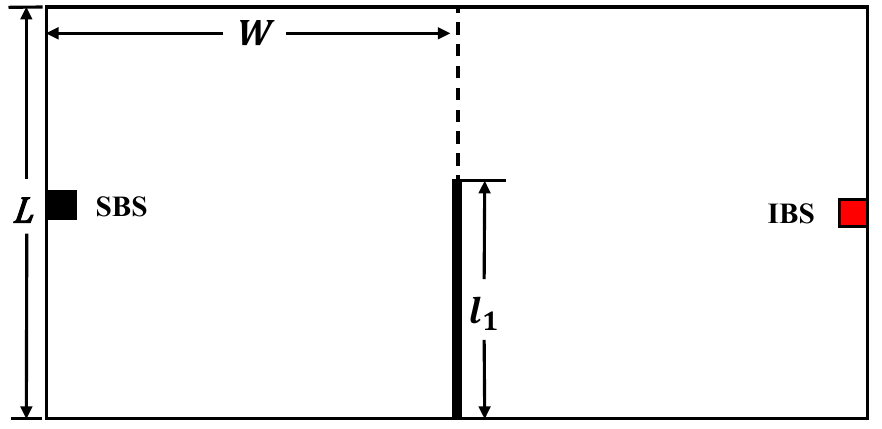}
		\caption{Layout 1.}
	\end{subfigure}
	\hfill
	\begin{subfigure}[t]{0.24\textwidth}
		\centering
		\includegraphics[width=\textwidth]{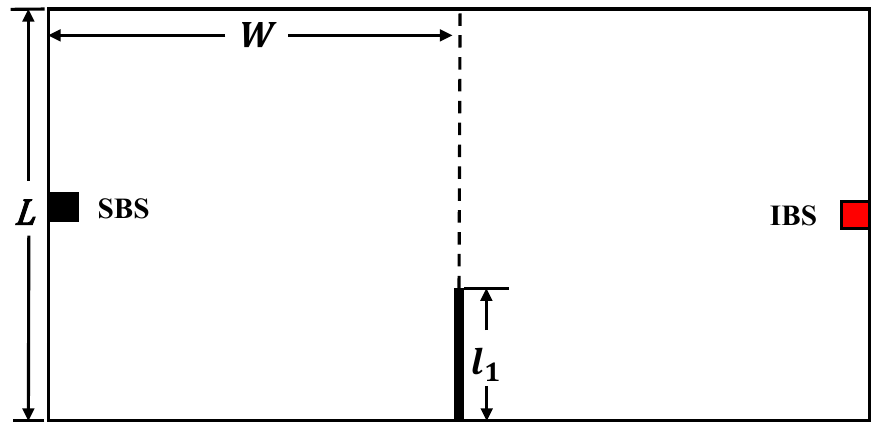}
		\caption{Layout 2.}
	\end{subfigure}
	\hfill
	\begin{subfigure}[t]{0.24\textwidth}
		\centering
		\includegraphics[width=\textwidth]{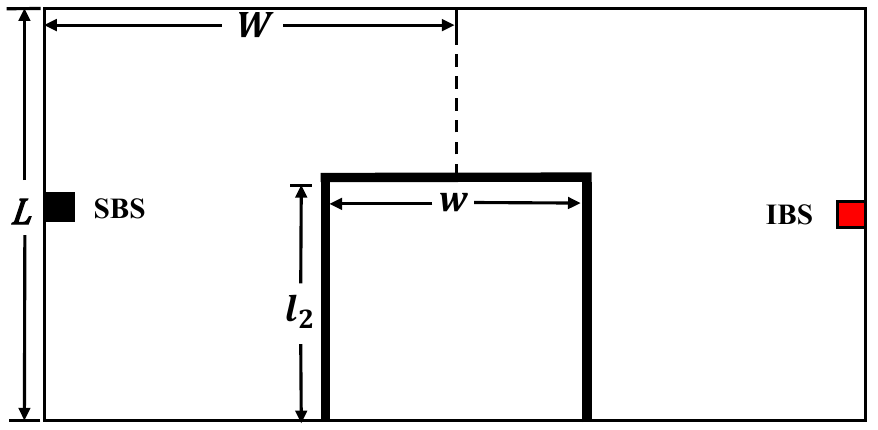}
		\caption{Layout 3.}
	\end{subfigure}
	\hfill
	\begin{subfigure}[t]{0.24\textwidth}
		\centering
		\includegraphics[width=\textwidth]{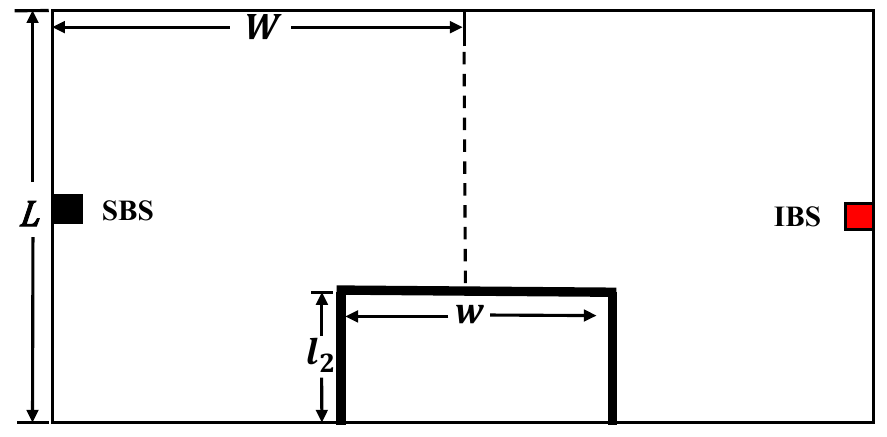}
		\caption{Layout 4.}
	\end{subfigure}
	\caption{The considered indoor layouts.}
	\label{fig:indoor_layout}
\end{figure*}

In the simulation configuration, four indoor layouts are considered, as shown in Fig.~\ref{fig:indoor_layout}. Layouts~1 and~2 are adapted from \cite{Jialing22} and represent two-room scenarios with different separating-wall lengths. Layouts~3 and~4 are adapted from \cite{Davenport13} and represent indoor scenarios with different internal-wall structures. In all layouts, the SBS is located at the centre of the left wall, and the IBS is located at the centre of the right wall. The UEs are uniformly distributed within the left-hand target region, which measures $10\times10$~m$^2$ in Layouts~1--2 and $6\times10$~m$^2$ in Layouts~3--4. The ray-tracing calculation includes direct, transmitted, and reflected rays, while scattered and diffracted components are omitted for computational simplicity. Reflected rays are considered up to double reflection because higher-order reflected paths are expected to contribute much less power in the considered indoor layouts.

The wall-bin length $L_u$ is set to 0.1~m and represents the IR-RIS deployment resolution. Unless otherwise specified, the physical simulation parameters and optimiser settings are summarised in Tables~\ref{tab:simulation_parameters} and \ref{tab:optimizer_parameters}, respectively. In Table~\ref{tab:optimizer_parameters}, $K_{\mathrm{sub}}$ denotes the number of wall bins searched by the corresponding optimiser. Thus, $K_{\mathrm{sub}}=K$ for the full-bin GA and SA baselines, while $K_{\mathrm{sub}}=K_{\mathrm{ID}}$ for the ID-based variants. The full-bin baselines use no ID guidance during initialisation or search, and restore feasibility by randomly removing active bins without refill. All GA and SA variants run for 120 iterations without early stopping, and reheating is enabled for both SA variants.

\begin{table}[!t]
	\centering
	\caption{Simulation Parameters}
	\label{tab:simulation_parameters}
	\begin{tabular}{ll}
		\toprule
		Parameter & Value \\
		\midrule
		Indoor layout & Layouts 1--4 in Fig.~\ref{fig:indoor_layout} \\
		UE sampling resolution & 0.1 m \\
		Free-space impedance $\eta$ & 377 $\Omega$ \\
		Wavelength $\lambda$ & 0.05 m \\
		Overall floor length & 20 m \\
		Overall floor width & 10 m \\
		Separating-wall length $l_1$ & 5 m (Layout 1), 3 m (Layout 2) \\
		Internal-wall height $l_2$ & 5 m (Layout 3), 3 m (Layout 4) \\
		Internal-wall width $w$ & 8 m (Layouts 3--4) \\
		Wall-bin length $L_u$ & 0.1 m \\
		Thermal noise $\sigma^2$ & -110 dBm \\
		BS transmit power & 23 dBm \\
		Carrier frequency & 6 GHz \\
		Reflection loss & 6 dB \\
		Wall penetration loss & 30 dB \cite{3gpp38901} \\
		\bottomrule
	\end{tabular}
\end{table}

\begin{table}[!t]
	\centering
	\caption{Optimization Parameters for GA and SA}
	\label{tab:optimizer_parameters}
	\scriptsize
	\setlength{\tabcolsep}{2pt}
	\begin{tabular}{@{}p{0.28\columnwidth}p{0.41\columnwidth}p{0.18\columnwidth}@{}}
		\toprule
		Algorithm & Parameter & Value \\
		\midrule
		GA and ID-based GA & Population size & 48 \\
		GA and ID-based GA & Generations & 120 \\
		GA and ID-based GA & Crossover prob. & 0.8 \\
		GA and ID-based GA & Mutation prob. & $1/K_{\mathrm{sub}}$ \\
		GA and ID-based GA & Elites & 1 \\
		SA and ID-based SA & Temperature steps & 120 \\
		SA and ID-based SA & Moves per step & 90 \\
		SA and ID-based SA & Initial temperature & 0.18 \\
		SA and ID-based SA & Cooling factor & 0.93 \\
		SA and ID-based SA & Reheat trigger & 25 steps \\
		SA and ID-based SA & Reheat decay & 0.90 \\
		All methods & Penalty in \eqref{eq:fitness} & 50 \\
		All methods & Improvement tolerance & $10^{-6}$ \\
		\bottomrule
	\end{tabular}
\end{table}

\subsection{Interference Distribution Analysis}

\begin{figure*}[!t]
	\centering
	\begin{subfigure}[t]{0.45\textwidth}
		\centering
		\includegraphics[width=\textwidth]{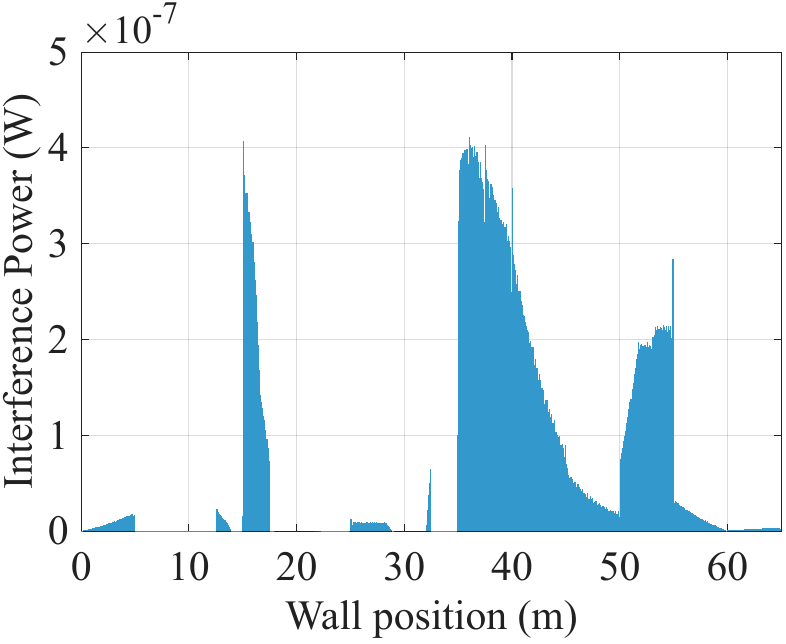}
		\caption{Layout 1.}
	\end{subfigure}
	\hfill
	\begin{subfigure}[t]{0.45\textwidth}
		\centering
		\includegraphics[width=\textwidth]{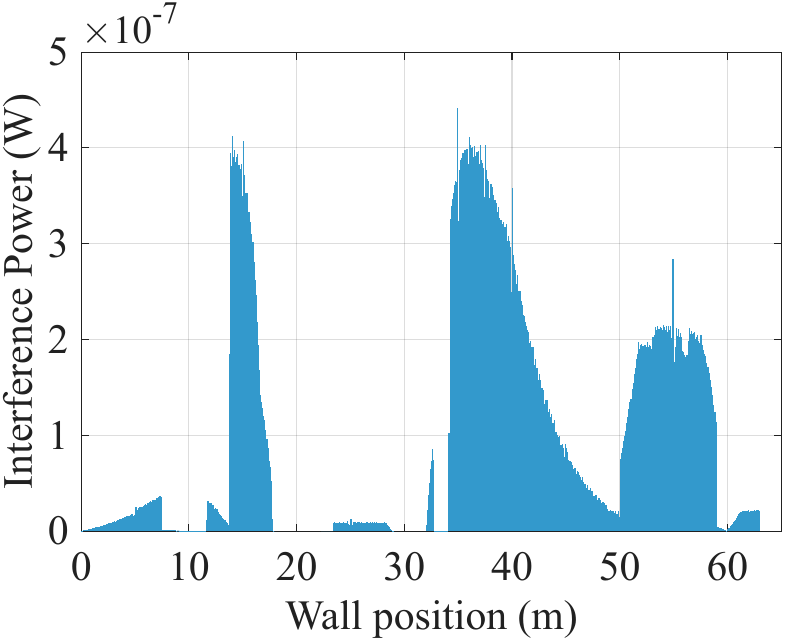}
		\caption{Layout 2.}
	\end{subfigure}
	\caption{Wall interference distributions in Layouts 1 and 2.}
	\label{fig:interference_distribution}
\end{figure*}

We first examine the ID of the considered indoor environments. Fig.~\ref{fig:interference_distribution} shows the interference distributions in Layouts 1 and 2 with separating-wall lengths of $l_1=5$ m and $l_1=3$ m, respectively. The wall positions are indexed from the bottom-left corner of the room at 0 m and increase in an anti-clockwise direction along the outer boundary, followed by the separating wall. Layout 1 shows a lower overall interference level along the walls than Layout 2. This is because more propagation paths intersect the longer separating wall and experience penetration loss. The results also show that strong interference consistently concentrates around wall positions of approximately 15 m, 36 m, and 55 m, corresponding to regions on the bottom wall in the right room, the top wall, and the left wall, respectively. These positions are intersected by strong reflected propagation paths and therefore make stronger contributions to the received interference.

\begin{figure*}[!t]
	\centering
	\begin{subfigure}[t]{0.31\textwidth}
		\centering
		\includegraphics[width=\textwidth]{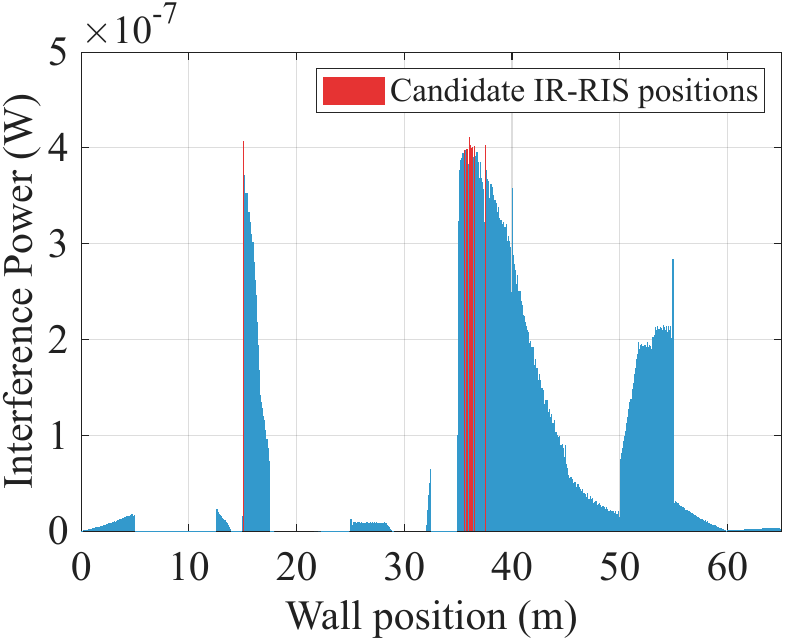}
		\caption{$L_{\mathrm{IR}}=1$ m.}
	\end{subfigure}
	\hfill
	\begin{subfigure}[t]{0.31\textwidth}
		\centering
		\includegraphics[width=\textwidth]{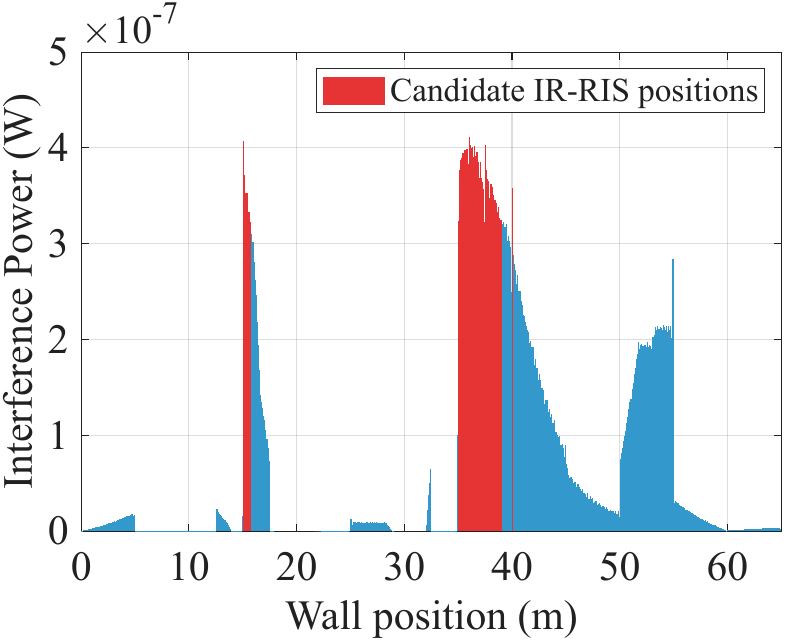}
		\caption{$L_{\mathrm{IR}}=5$ m.}
	\end{subfigure}
	\hfill
	\begin{subfigure}[t]{0.31\textwidth}
		\centering
		\includegraphics[width=\textwidth]{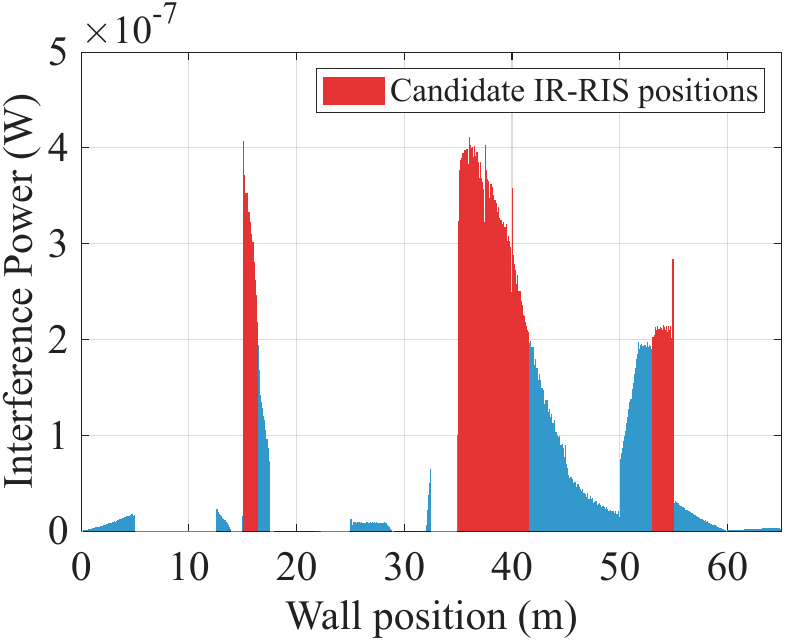}
		\caption{$L_{\mathrm{IR}}=10$ m.}
	\end{subfigure}
	\caption{Candidate IR-RIS positions in Layout 1 for different total IR-RIS lengths.}
	\label{fig:candidate_pos}
\end{figure*}

Fig.~\ref{fig:candidate_pos} illustrates the candidate IR-RIS positions identified by the proposed deployment framework in Layout 1 for different total IR-RIS lengths, with $L_{\mathrm{IR}}=1$, 5, and 10 m. Here, only the total IR-RIS length is constrained. The framework consistently selects wall regions with the strongest interference power as candidate deployment positions. For smaller $L_{\mathrm{IR}}$, only limited portions of the dominant interference regions can be covered, leading to more localised deployments. As $L_{\mathrm{IR}}$ increases, longer wall segments can be assigned to IR-RIS, enabling broader coverage of high-interference regions.

\subsection{Spectral Efficiency Comparison}

\subsubsection{Impact of Cost Ratio}

\begin{figure}[!t]
	\centering
	\includegraphics[width=0.48\textwidth]{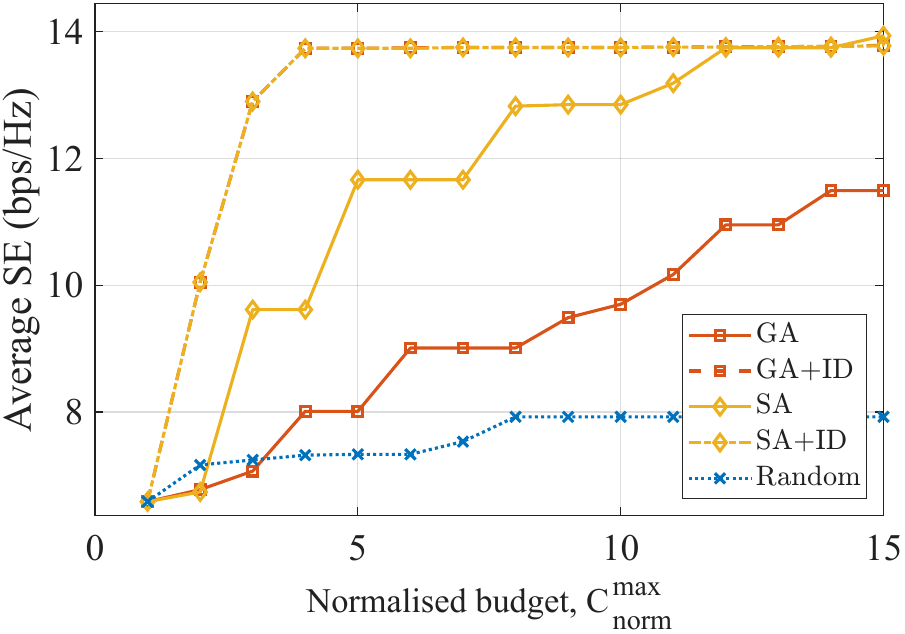}
	\caption{Average SE versus normalised deployment budget in Layout 3 with $C_{\mathrm{ratio}}=0.5$.}
	\label{fig:se_cnorm_ratio05}
\end{figure}

\begin{figure}[!t]
	\centering
	\includegraphics[width=0.48\textwidth]{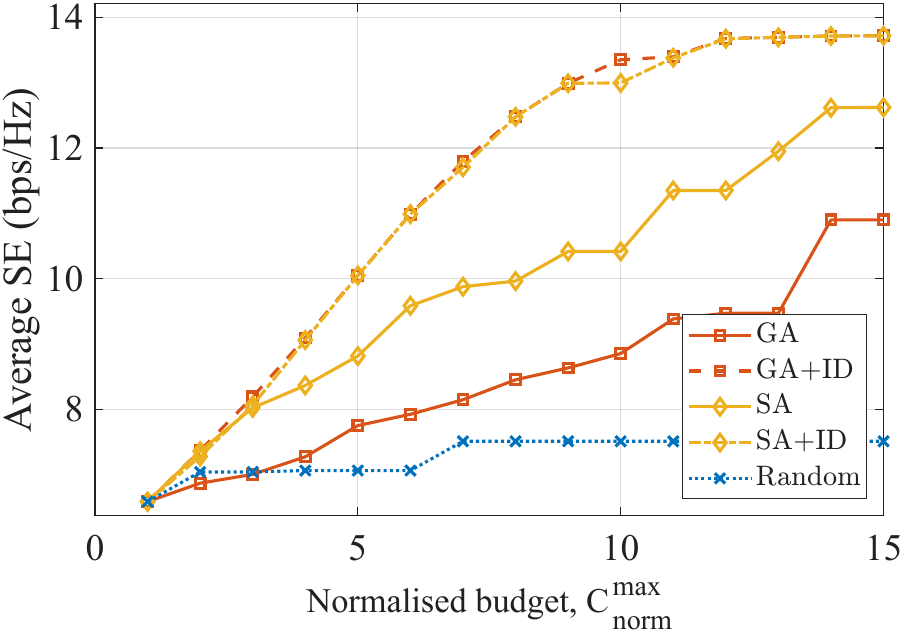}
	\caption{Average SE versus normalised deployment budget in Layout 3 with $C_{\mathrm{ratio}}=2.0$.}
	\label{fig:se_cnorm_ratio20}
\end{figure}

Figs.~\ref{fig:se_cnorm_ratio05} and \ref{fig:se_cnorm_ratio20} compare the average SE under the proposed normalised deployment cost in Layout 3. The two figures correspond to $C_{\mathrm{ratio}}=0.5$ and $C_{\mathrm{ratio}}=2.0$, respectively. Since the cost is normalised by the control-unit cost, each IR-RIS panel contributes one fixed cost unit, while each active RIS bin contributes $C_{\mathrm{ratio}}L_u$. A smaller $C_{\mathrm{ratio}}$ therefore means that extending an already deployed IR-RIS panel consumes less normalised budget, whereas a larger $C_{\mathrm{ratio}}$ makes each additional length increment more costly.

Overall, the ID-based GA and ID-based SA reach the high-SE region much earlier than the non-ID methods. In Fig.~\ref{fig:se_cnorm_ratio05}, when $C_{\mathrm{norm}}^{\max}=5$, the ID-based GA and ID-based SA both achieve approximately 13.74 bps/Hz. At the same budget, GA and SA achieve about 8.01 bps/Hz and 11.67 bps/Hz, respectively, while random deployment remains around 7.33 bps/Hz. This corresponds to a gain of about 2.08--5.73 bps/Hz over the non-ID optimisers and about 6.41 bps/Hz over random deployment.

In Fig.~\ref{fig:se_cnorm_ratio20}, the ID-based methods still generally outperform GA, SA, and random deployment. For example, at $C_{\mathrm{norm}}^{\max}=10$, the ID-based GA and ID-based SA achieve around 13.35 and 13.00 bps/Hz, respectively, corresponding to improvements of 50.8\% over GA and 24.8\% over SA. However, the curves approach the saturation region more gradually and require a larger budget, around $C_{\mathrm{norm}}^{\max}=12$--14, to reach the highest SE region. These results show that the proposed ID information is valuable under both cost ratios, but the deployment behaviour depends on the relative cost of RIS length and control hardware.

\subsubsection{Impact of Indoor Layout}

\begin{figure}[!t]
	\centering
	\includegraphics[width=0.48\textwidth]{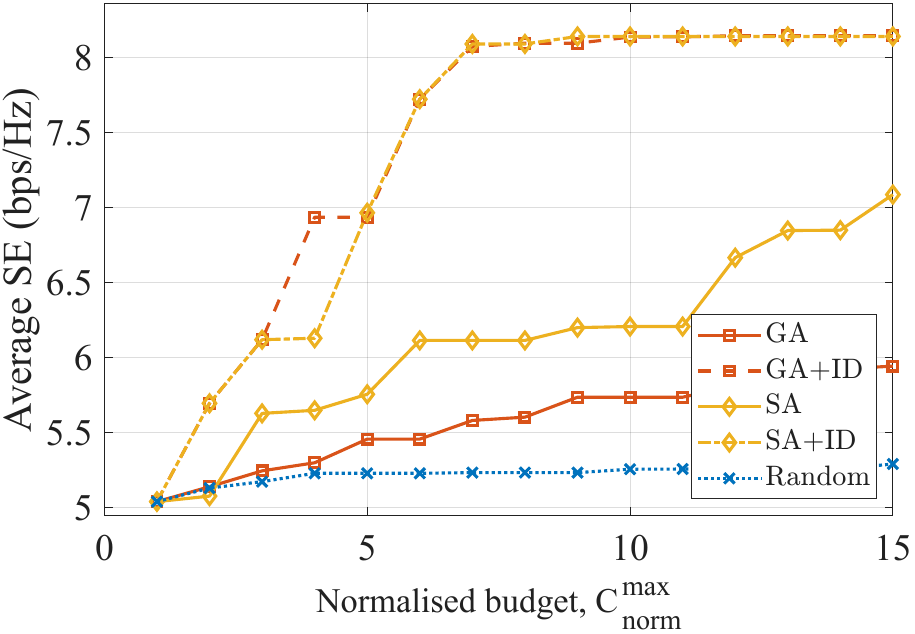}
	\caption{Average SE versus normalised deployment budget in Layout 1 with $C_{\mathrm{ratio}}=0.5$.}
	\label{fig:se_layout1_w5}
\end{figure}

\begin{figure}[!t]
	\centering
	\includegraphics[width=0.48\textwidth]{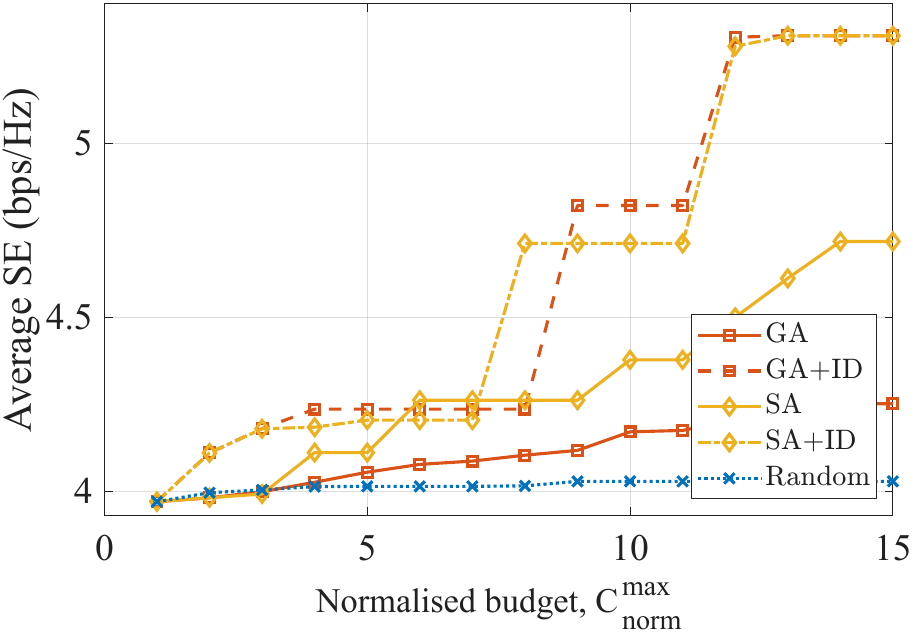}
	\caption{Average SE versus normalised deployment budget in Layout 2 with $C_{\mathrm{ratio}}=0.5$.}
	\label{fig:se_layout1_w3}
\end{figure}

\begin{figure}[t]
	\centering
	\includegraphics[width=0.48\textwidth]{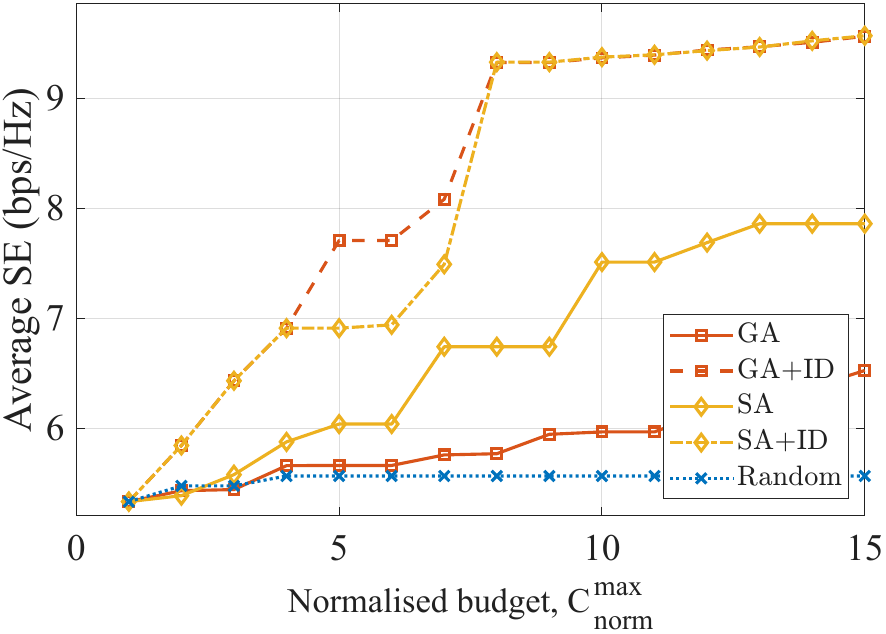}
	\caption{Average SE versus normalised deployment budget in Layout 4 with $C_{\mathrm{ratio}}=0.5$.}
	\label{fig:se_layout2_w3}
\end{figure}

Figs.~\ref{fig:se_cnorm_ratio05} and \ref{fig:se_layout1_w5}--\ref{fig:se_layout2_w3} compare the SE performance under the four indoor layouts in Fig.~\ref{fig:indoor_layout}. Layouts 1 and 3 contain longer blocking structures, while Layouts 2 and 4 are more open. Across all four cases, the ID-based GA and ID-based SA generally achieve higher SE than the non-ID methods, showing the robustness of the proposed ID-based framework across the considered room geometries. For example, at $C_{\mathrm{norm}}^{\max}=10$ and $C_{\mathrm{ratio}}=0.5$, the ID-based GA improves SE over GA by approximately 41.9\%, 15.6\%, 41.8\%, and 56.9\% in Layouts 1--4, respectively.

The magnitude of the gain varies noticeably between layouts. Taking random deployment as a reference, the best ID-based solutions provide a maximum SE improvement of approximately 2.91 bps/Hz (55.6\%) in Layout 1 and 6.42 bps/Hz (87.8\%) in Layout 3. The corresponding improvements are smaller in their more open counterparts, with gains of about 1.28 bps/Hz (31.8\%) in Layout 2 and 4.00 bps/Hz (71.9\%) in Layout 4. Layout 3 therefore provides the largest gain in both absolute and relative terms. This difference is consistent with the underlying propagation mechanisms. In Layouts 2 and 4, a larger part of the interference can propagate through direct paths. Since a wall-mounted IR-RIS only suppresses interference paths that intersect the deployed surface, it cannot suppress direct interference paths that bypass the IR-RIS. The improvement is therefore more moderate in these layouts.

\subsection{Convergence Behavior}

\begin{figure}[!t]
	\centering
	\includegraphics[width=0.48\textwidth]{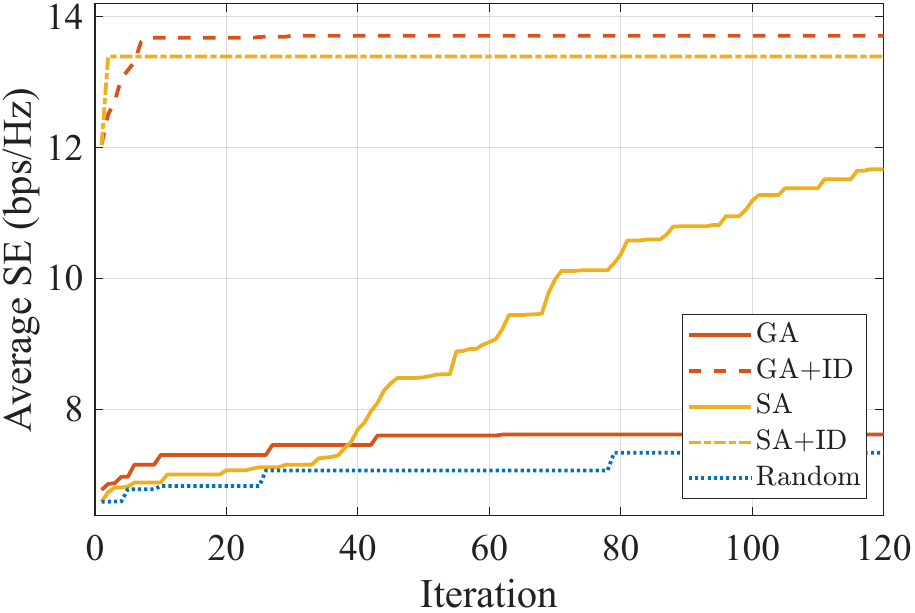}
	\caption{Convergence comparison in Layout 3 with $C_{\mathrm{ratio}}=0.5$ and $C_{\mathrm{norm}}^{\max}=5$.}
	\label{fig:convergence_ratio05_cnorm5}
\end{figure}

\begin{figure}[!t]
	\centering
	\includegraphics[width=0.48\textwidth]{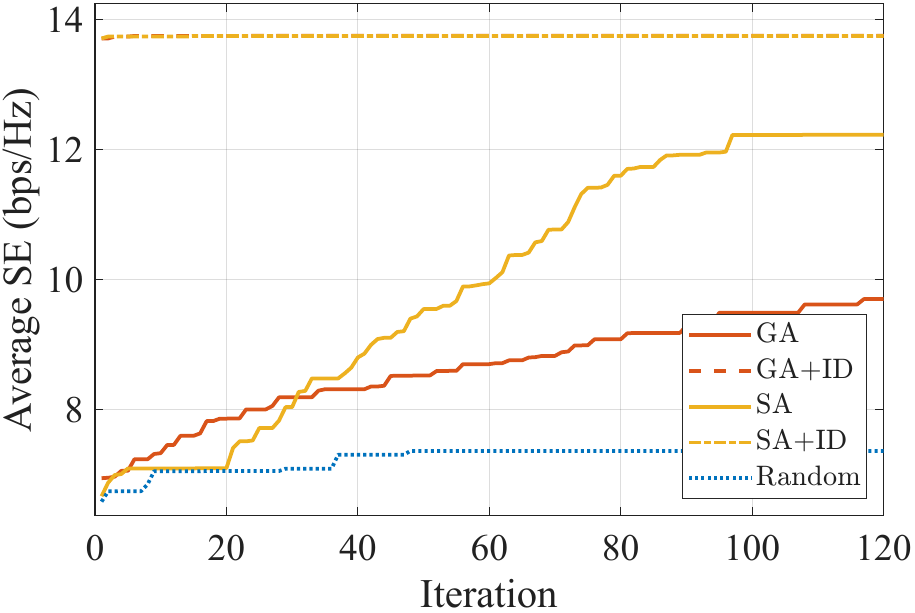}
	\caption{Convergence comparison in Layout 3 with $C_{\mathrm{ratio}}=0.5$ and $C_{\mathrm{norm}}^{\max}=10$.}
	\label{fig:convergence_ratio05_cnorm10}
\end{figure}

\begin{figure}[!t]
	\centering
	\includegraphics[width=0.48\textwidth]{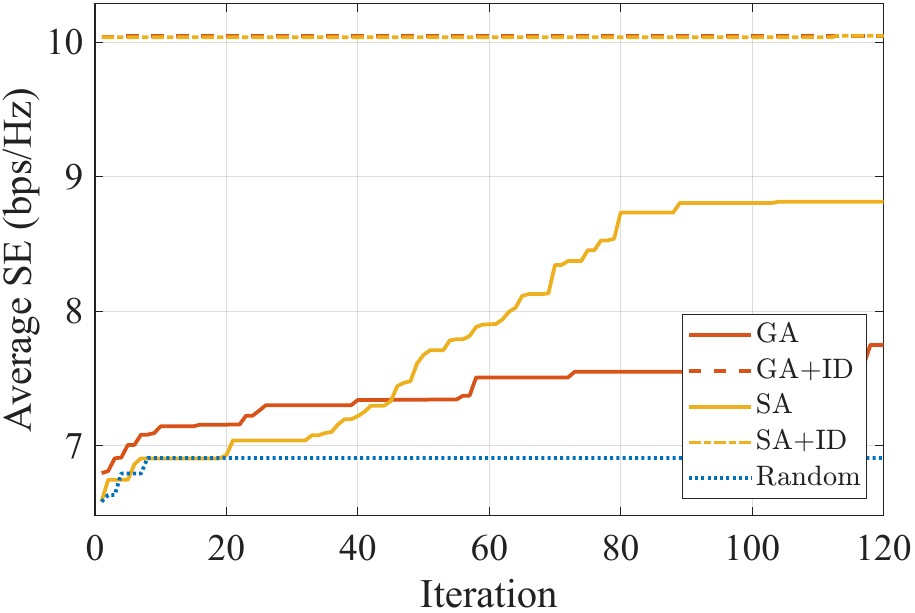}
	\caption{Convergence comparison in Layout 3 with $C_{\mathrm{ratio}}=2.0$ and $C_{\mathrm{norm}}^{\max}=5$.}
	\label{fig:convergence_ratio20_cnorm5}
\end{figure}

\begin{figure}[!t]
	\centering
	\includegraphics[width=0.48\textwidth]{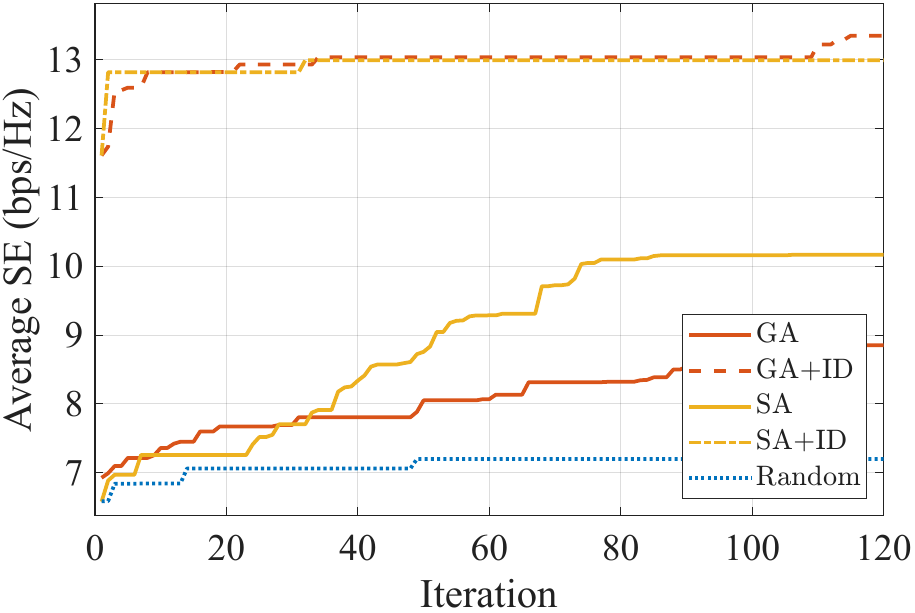}
	\caption{Convergence comparison in Layout 3 with $C_{\mathrm{ratio}}=2.0$ and $C_{\mathrm{norm}}^{\max}=10$.}
	\label{fig:convergence_ratio20_cnorm10}
\end{figure}

Figs.~\ref{fig:convergence_ratio05_cnorm5}--\ref{fig:convergence_ratio20_cnorm10} show the convergence of the average SE in Layout 3 under two normalised deployment budgets, $C_{\mathrm{norm}}^{\max}=5$ and $C_{\mathrm{norm}}^{\max}=10$, and two cost ratios, $C_{\mathrm{ratio}}=0.5$ and $C_{\mathrm{ratio}}=2.0$. These figures focus on the optimisation process itself and show how quickly each method identifies an effective feasible deployment under the same iteration limit.

Across all four cases, the ID-based GA and ID-based SA start from substantially higher SE than their non-ID counterparts. This behaviour is consistent with the combined effect of the two complementary roles of the ID: it provides a feasible warm-start deployment and restricts the subsequent search to wall regions that are relevant to the dominant interference paths. The optimiser therefore refines the panel arrangement and coverage lengths around interference-critical regions instead of first discovering useful wall positions through random exploration. As a result, most ID-based curves reach a stable plateau within 60 iterations, whereas the full-bin GA and SA improve more gradually because a larger part of their search effort is spent on regions with limited influence on the dominant interference paths. The consistent trend for both GA and SA indicates that the benefit arises from the shared environment-aware guidance rather than from one particular metaheuristic.

\subsection{Computational Efficiency}
\label{subsec:runtime_comparison}

Finally, we evaluate the core computational claim of the environment-aware framework by separating the savings from path-record reuse and ID-guided search. Table~\ref{tab:runtime} reports a representative wall-clock runtime comparison in Layout 3 with $C_{\mathrm{ratio}}=0.5$ and $C_{\mathrm{norm}}=10$. The measurements were carried out on an Alienware Aurora ACT1250 desktop with an Intel Core Ultra 9 285K CPU, 128 GB memory rated at 5600 MT/s, and an NVIDIA GeForce RTX 5080 GPU. All methods were executed sequentially using the same 24-worker pool, with pool-startup time excluded. For the direct GA and SA baselines, every fitness evaluation actually reruns deterministic ray tracing. This produces 5,760 ray-tracing runs for GA and 10,711 for SA under the implemented evaluation schedule. In contrast, each path-record-based method traces the environment once and reuses the resulting records throughout optimisation. The reported total includes this one-time construction cost and ID construction time for the ID-based methods.

\begin{table}[!t]
	\centering
	\caption{Measured wall-clock runtime in Layout 3 with $C_{\mathrm{ratio}}=0.5$ and $C_{\mathrm{norm}}=10$.}
	\label{tab:runtime}
	\begin{tabular}{lccc}
		\toprule
		Method & RT runs & Optimisation (s) & Total (s) \\
		\midrule
		Direct GA & 5,760 & 1579.7 & 6369.6 \\
		Direct SA & 10,711 & 2978.6 & 11734.8 \\
		GA with path records & 1 & 679.5 & 681.6 \\
		SA with path records & 1 & 1760.5 & 1762.6 \\
		ID-based GA & 1 & 105.7 & 108.4 \\
		ID-based SA & 1 & 91.7 & 94.4 \\
		\bottomrule
	\end{tabular}
\end{table}

The measured runtime comparison makes the two sources of computational saving explicit. Reusing path records reduces the GA runtime from 6369.6 s to 681.6 s, corresponding to a $9.3\times$ speedup, and reduces the SA runtime from 11734.8 s to 1762.6 s, corresponding to a $6.7\times$ speedup. ID guidance then further reduces the full-bin path-record runtime from 681.6 s to 108.4 s for GA and from 1762.6 s to 94.4 s for SA, providing additional speedups of $6.3\times$ and $18.7\times$, respectively. Overall, the combined path-record and ID-guided framework accelerates GA by $58.8\times$ and SA by $124.3\times$ relative to their direct ray-tracing-coupled counterparts.

\section{Conclusion}
\label{sec:conclusion}

This paper developed an environment-aware framework for area-based IR-RIS deployment in indoor dense networks. Transmitted and reflected interference paths are used to guide the selection of deployment locations and coverage lengths under a budget that accounts for RIS length and separate control units. The same path records are reused to evaluate candidate deployments and construct the ID for guiding GA and SA. Results across four indoor layouts show that ID guidance improves average SE over most tested budgets, with gains of up to 5.84~bps/Hz over the corresponding full-bin methods. The gain depends on the layout and budget, showing the importance of the indoor environment to the performance of IR-RIS deployment. ID-guided initial deployments also help the search reach high SE with fewer iterations. In the representative measured comparison, path-record reuse and ID-guided search together reduce runtime by up to a factor of $124.3$ relative to direct ray-tracing-coupled optimisation.

Future work will extend the current model to account for changes in indoor geometry and BS locations. It will also incorporate measured IR-RIS responses with angle and frequency dependence to relax the ideal absorption assumption.

\bibliographystyle{IEEEtran}
\bibliography{references}

\begin{thebibliography}{10}
\providecommand{\url}[1]{#1}
\csname url@samestyle\endcsname
\providecommand{\newblock}{\relax}
\providecommand{\bibinfo}[2]{#2}
\providecommand{\BIBentrySTDinterwordspacing}{\spaceskip=0pt\relax}
\providecommand{\BIBentryALTinterwordstretchfactor}{4}
\providecommand{\BIBentryALTinterwordspacing}{\spaceskip=\fontdimen2\font plus
\BIBentryALTinterwordstretchfactor\fontdimen3\font minus
  \fontdimen4\font\relax}
\providecommand{\BIBforeignlanguage}[2]{{%
\expandafter\ifx\csname l@#1\endcsname\relax
\typeout{** WARNING: IEEEtran.bst: No hyphenation pattern has been}%
\typeout{** loaded for the language `#1'. Using the pattern for}%
\typeout{** the default language instead.}%
\else
\language=\csname l@#1\endcsname
\fi
#2}}
\providecommand{\BIBdecl}{\relax}
\BIBdecl

\bibitem{jzhang22}
J.~Zhang, A.~A. Glazunov, W.~Yang, and J.~Zhang, ``Fundamental wireless
  performance of a building,'' \emph{IEEE Wireless Communications}, vol.~29,
  no.~1, pp. 186--193, 2022.

\bibitem{yatong20}
Y.~Wang, G.~Feng, Y.~Sun, S.~Qin, and Y.-C. Liang, ``Decentralized learning
  based indoor interference mitigation for 5g-and-beyond systems,'' \emph{IEEE
  Transactions on Vehicular Technology}, vol.~69, no.~10, pp. 12\,124--12\,135,
  2020.

\bibitem{zhengqing15}
Z.~Yun and M.~F. Iskander, ``Ray tracing for radio propagation modeling:
  Principles and applications,'' \emph{IEEE Access}, vol.~3, pp. 1089--1100,
  2015.

\bibitem{Hu2026Deploying}
H.~Hu, J.~Zhang, W.~Xi, and J.~Zhang, ``Deploying indoor reconfigurable
  intelligent surfaces for interference reduction,'' \emph{IEEE Wireless
  Communications}, vol.~33, no.~2, pp. 159--167, 2026.

\bibitem{Jianpeng23}
J.~Xu, B.~Ai, and T.~Q.~S. Quek, ``Toward interference suppression: Ris-aided
  high-speed railway networks via deep reinforcement learning,'' \emph{IEEE
  Transactions on Wireless Communications}, vol.~22, no.~6, pp. 4188--4201,
  2023.

\bibitem{linsong24}
L.~Du, Q.~Liang, Z.~Ma, and P.~Fan, ``Over-the-air interference suppression
  using reconfigurable intelligent surface with discrete reflection
  coefficients (drc) design,'' \emph{IEEE Transactions on Vehicular
  Technology}, vol.~73, no.~5, pp. 7310--7315, 2024.

\bibitem{Sasmita22}
S.~Dash, C.~Psomas, I.~Krikidis, I.~F. Akyildiz, and A.~Pitsillides, ``Active
  control of thz waves in wireless environments using graphene-based ris,''
  \emph{IEEE Transactions on Antennas and Propagation}, vol.~70, no.~10, pp.
  8785--8797, 2022.

\bibitem{watt12}
\BIBentryALTinterwordspacing
C.~M. Watts, X.~Liu, and W.~J. Padilla, ``Metamaterial electromagnetic wave
  absorbers,'' \emph{Advanced Materials}, vol.~24, no.~23, pp. OP98--OP120,
  2012. [Online]. Available:
  \url{https://advanced.onlinelibrary.wiley.com/doi/abs/10.1002/adma.201200674}
\BIBentrySTDinterwordspacing

\bibitem{Davenport13}
C.~J. Davenport, J.~M. Rigelsford, J.~Zhang, and H.~Altan, ``Periodic comb
  reflection frequency selective surface for interference reduction,'' in
  \emph{2013 Loughborough Antennas and Propagation Conference (LAPC)}, 2013,
  pp. 615--618.

\bibitem{Rubab22}
N.~Rubab, S.~Zeb, A.~Mahmood, S.~A. Hassan, M.~I. Ashraf, and M.~Gidlund,
  ``Interference mitigation in ris-assisted 6g systems for indoor industrial
  iot networks,'' in \emph{2022 IEEE 12th Sensor Array and Multichannel Signal
  Processing Workshop (SAM)}, 2022, pp. 211--215.

\bibitem{Rodriguez20}
J.-V. Rodriguez, M.~Gustafsson, J.-M. Molina-Garcia-Pardo, L.~Juan-Llacer, and
  I.~Rodriguez-Rodriguez, ``Frequency-selective wallpaper for indoor
  interference reduction and {MIMO} capacity improvement,'' \emph{Symmetry},
  vol.~12, no.~5, p. 695, 2020.

\bibitem{Liang2024}
\BIBentryALTinterwordspacing
J.~C. Liang, L.~Zhang, Z.~Luo, R.~Z. Jiang, Z.~W. Cheng, S.~R. Wang, M.~K. Sun,
  S.~Jin, Q.~Cheng, and T.~J. Cui, ``A filtering reconfigurable intelligent
  surface for interference-free wireless communications,'' \emph{Nature
  Communications}, vol.~15, no.~1, p. 3838, 2024. [Online]. Available:
  \url{https://doi.org/10.1038/s41467-024-47865-6}
\BIBentrySTDinterwordspacing

\bibitem{Xi2026IRRIS}
W.~Xi, H.~Hu, J.~Zhang, and J.~Zhang, ``Interference reduction {RIS} assisted
  indoor dense networks,'' \emph{IEEE Transactions on Vehicular Technology},
  vol.~75, no.~6, pp. 12\,108--12\,113, 2026.

\bibitem{lin2024evaluation}
J.~Lin, H.~Hu, Y.~Huang, J.~Zhang, and J.~Zhang, ``Evaluation of building
  wireless performance for indoor device-to-device networks,'' \emph{IEEE
  Transactions on Green Communications and Networking}, vol.~8, no.~1, pp.
  150--161, Mar. 2024.

\bibitem{Landy2008}
N.~I. Landy, S.~Sajuyigbe, J.~J. Mock, D.~R. Smith, and W.~J. Padilla,
  ``Perfect metamaterial absorber,'' \emph{Physical Review Letters}, vol. 100,
  no.~20, p. 207402, 2008.

\bibitem{ETSI_RIS004}
{ETSI}, ``Reconfigurable intelligent surfaces ({RIS}); implementation and
  practical considerations,'' ETSI, Tech. Rep. GR RIS 004, Mar. 2025.

\bibitem{Jialing22}
J.~Huang, C.-X. Wang, Y.~Sun, J.~Huang, and F.-C. Zheng, ``A novel ray tracing
  based 6g ris wireless channel model and ris deployment studies in indoor
  scenarios,'' in \emph{2022 IEEE 33rd Annual International Symposium on
  Personal, Indoor and Mobile Radio Communications (PIMRC)}, 2022, pp.
  884--889.

\bibitem{3gpp38901}
{3GPP}, ``{Study on channel model for frequencies from 0.5 to 100 GHz (Release
  18)},'' 3rd Generation Partnership Project (3GPP), TR 38.901, Mar. 2024.

\end{thebibliography}

\end{document}